\documentclass[acmsmall,screen]{acmart}

\usepackage[pagewise]{lineno}
 \rightlinenumbers

\AtBeginDocument{%
  }

\setcopyright{none}
\renewcommand\footnotetextcopyrightpermission[1]{}

\usepackage{booktabs}
\usepackage{multirow}
\usepackage{makecell}

\usepackage{enumitem}

\usepackage{listings,framed,xcolor}
\definecolor{lgray}{rgb}{0.95,0.95,0.95}
\usepackage{tabularx}

\usepackage{multirow}
\usepackage{mathrsfs}
\usepackage{algorithmic}
\usepackage[ruled,linesnumbered]{algorithm2e}
\SetKwRepeat{Do}{do}{while}

\usepackage[most]{tcolorbox}
\lstdefinestyle{mystyle}{
    language=Java,
    basicstyle=\ttfamily\footnotesize,
    keywordstyle=\bfseries\color{blue!60!black},
    commentstyle=\itshape\color{green!40!black},
    stringstyle=\color{purple!60!black},
    showstringspaces=false,
    breaklines=true,
    breakatwhitespace=true,
    tabsize=2,
    frame=none,
    aboveskip=0pt,
    belowskip=0pt
}

\newcommand{\chconflict}{\ensuremath{\bullet}}
\newcommand{\chaligned}{\ensuremath{\circ}}

\usepackage{subcaption}

\definecolor{BOneColor}{HTML}{1F77B4}
\definecolor{BTwoColor}{HTML}{FF7F0E}
\definecolor{BThreeColor}{HTML}{2CA02C}
\definecolor{BFourColor}{HTML}{D62728}
\definecolor{SemGuardColor}{HTML}{9467BD}

\newcounter{DaveCommentCounter}
\newcommand{\ddu}[1]{
    \stepcounter{DaveCommentCounter}
    \textcolor{blue}{\textit{/**Dave's comment [\arabic{DaveCommentCounter}]: I don't understand the intended meaning in the next sentence. Please revise/delete/explain. **/}}
}

\newcommand{\dns}[1]{
    \stepcounter{DaveCommentCounter}
    \textcolor{blue}{\textit{/**Dave's comment [\arabic{DaveCommentCounter}]: I'm not sure that I have captured the intended meaning in the next sentence. Please check/confirm. **/}}
}

\newcounter{AbelCommentCounter}
\newcommand{\addu}[1]{
    \stepcounter{AbelCommentCounter}
    \textcolor{orange}{\textit{/**Abel's comment [\arabic{AbelCommentCounter}]: I don't understand the intended meaning in the next sentence. Please revise/delete/explain. **/}}
}

\newcommand{\adns}[1]{
    \stepcounter{AbelCommentCounter}
    \textcolor{orange}{\textit{/**Abel's comment [\arabic{AbelCommentCounter}]: I'm not sure that I have captured the intended meaning in the next sentence. Please check/confirm. **/}}
}

\begin{document}

\title{Semantic Conflicts in Web Forms: Robustness Testing for Data-Minimizing Web Agents}
\author{Tao Li}
\orcid{0009-0001-7413-9692}
\email{abelli@buaa.edu.cn}
\affiliation{
  \institution{School of Artificial Intelligence (Institute of Artificial Intelligence), Beihang University}
  \city{Beijing}
  \postcode{100191}
  \country{China}
}

\author{Jiaxing Xu}
\orcid{0009-0002-1702-313X}
\email{jxxu25@stu.pku.edu.cn}
\affiliation{
  \institution{School of Software and Microelectronics, Peking University}
  \city{Beijing}
  \postcode{100191}
  \country{China}
}

\author{Chenhui Cui}
\orcid{0009-0004-8746-316X}
\email{3230002105@student.must.edu.mo}
\affiliation{
  \institution{School of Computer Science and Engineering, Macau University of Science and Technology}
  \city{Macao SAR}
  \postcode{999078}
  \country{China}
}

\author{Xiarun Chen}
\orcid{0009-0002-1789-4584}
\email{xiar\_c@pku.edu.cn}
\affiliation{
  \institution{School of Software and Microelectronics, Peking University}
  \city{Beijing}
  \postcode{100191}
  \country{China}
}

\author{Rubing Huang}
\orcid{0000-0002-1769-6126}
\email{rbhuang@must.edu.mo}
\authornote{Rubing Huang and Zhaoxin Fan are the corresponding authors.}
\affiliation{
  \institution{School of Computer Science and Engineering, Macau University of Science and Technology}
  \city{Macao SAR}
  \postcode{999078}
  \country{China}
}

\author{Dave Towey}
\email{dave.towey@nottingham.edu.cn}
\orcid{0000-0003-0877-4353}
\affiliation{
  \institution{School of Computer Science, University of Nottingham Ningbo China}
  \city{Ningbo}
  \state{Zhejiang}
  \postcode{315100}
  \country{China}
  }

\author{Zhaoxin Fan}
\orcid{0000-0002-6324-1712}
\email{zhaoxinf@buaa.edu.cn}
\authornotemark[1]
\affiliation{
  \institution{School of Artificial Intelligence (Institute of Artificial Intelligence), Beihang University}
  \city{Beijing}
  \postcode{100191}
  \country{China}
}

\author{Wenjun Wu}
\orcid{0000-0003-2998-8828}
\email{wwj09315@buaa.edu.cn}
\affiliation{
  \institution{School of Artificial Intelligence (Institute of Artificial Intelligence), Beihang University}
  \city{Beijing}
  \postcode{100191}
  \country{China}
}

\author{Tsong Yueh Chen}
\email{tychen@swin.edu.au}
\orcid{0000-0003-3578-0994}
\affiliation{
  \institution{Department of Computing Technologies, Swinburne University of Technology}
  \postcode{3122}
  \city{Melbourne}
  \state{Victoria}
  \country{Australia}
}
\renewcommand{\shortauthors}{Li et al.}

\begin{abstract}
    Web-form semantics refers to the user-facing, machine-readable, and accessibility information for a field that indicates the field's meaning.
    Web agents use these semantics when determining what personal information to present or disclose. 
    Previous relevant studies have not systematically tested whether or not \emph{data minimization}
    ---
    the disclosure of only that information required by the task
    ---
    remains robust when there are conflicts between the user-facing and the machine-readable or assistive semantics, a situation we call \emph{semantic conflict}.   
    This paper reports on a study of the effects of these semantic conflicts on disclosure behavior:
    We examine how to test for them, and explore how to mitigate their impact.
    We evaluated 1500 candidate semantic conflicts from Common Crawl, each paired with a matched control (constructed by repairing the conflicting signal)
    ---
    the studied signals were the \texttt{name}, \texttt{type}, and \texttt{autocomplete} field attributes and ARIA metadata.
    The study involved six agent configurations: 
    Two based on the Document Object Model (DOM);
    two based on the accessibility tree (AXTree);
    one using only screenshots; and 
    one combining screenshots with the AXTree.
    Relative to the matched controls, the conflicts increased the \emph{wrong-attribute disclosure rate} (WADR)
    ---
    the rate at which the agent selected a profile attribute that differed from the field reference
    ---
    from 14.8\% to 38.1\% and from 13.2\% to 35.3\% for the two DOM-based configurations, but produced almost no change for the screenshot-only configuration (29.4\% to 29.3\%).
    The other three configurations also showed much smaller WADR changes, ranging from 0.9 to 1.5 percentage points. 
    On the 228 pairs for which the experts agreed on a set of acceptable attributes, allowing those alternatives reduced the increases for the two DOM-based configurations from 15.8 to 5.3 percentage points and from 16.2 to 6.1, respectively. Bounds for all 400 audited pairs included zero.
    The impact across 16 controlled conditions (manipulating \texttt{name}, \texttt{type}, \texttt{autocomplete}, and \emph{Accessible Rich Internet Applications}, ARIA) depended on the \emph{semantic observability}:
    Whether or not the page representation provided to the agent contained the conflicting signal
    ---
    the page representation is how the page information was provided to the agent (such as through the DOM, AXTree, screenshot, or their combination).
    The largest effect was for an ARIA conflict in an AXTree-based configuration, where the WADR increased by 97.3 percentage points. 
    Across the 400 ARIA-only requests for this configuration, we detected only the competing field cue.
    In this paper, we introduce \emph{SemGuard},
    a semantic-conflict-aware robustness-testing approach.
    In experiments to evaluate its effectiveness, SemGuard exposed 887 failed test executions across four configurations, compared with 418 for \emph{unguided semantic-conflict generation} (USCG), the baseline with the highest failure yield, under the same fixed test budget.
    (USCG did, however, expose a greater variety of failures.) 
    With the available mutations and their frequencies held fixed, the fixed assignment did not expose significantly more failures than random assignment at any tested budget.
    On the evaluated screenshot-plus-AXTree configuration, prioritizing the task and user-facing field purpose over conflicting semantic information reduced the WADR from 9.3\% to 1.0\%, and increased the task success from 89.9\% to 98.2\%.    
    Overall, the effects of semantic conflicts were representation-dependent, and varied with the conflicting semantic information available to the agent.
\end{abstract}



\received{28 December 2026}

\maketitle

\section{Introduction}
\label{SEC:Introduction}

Agents based on large language models (LLMs) can interact with web interfaces, and carry out realistic user tasks (including online shopping, information retrieval, account management, and knowledge-work workflows)
~\cite{yao2022webshop,deng2023mind2web,zhou2024webarena,drouin2024workarena,lu2024weblinx}.
Recent 
benchmarks and frameworks 
---
task suites and evaluation environments for assessing web-agent capabilities and task completion
---
have expanded web-agent evaluation for multimodal and end-to-end interaction~\cite{liu2024agentbench,he2024webvoyager,koh2024visualwebarena,chezelles2025browsergym,srivastava2026warc}.
However, task completion on its own is not a sufficient measure when an agent interacts with personal information:
An agent may successfully submit a form, but reveal or disclose a user attribute that the task did not require.

Most web-agent evaluations assess capabilities such as reasoning, navigation, action selection, and task completion~\cite{deng2023mind2web,zhou2024webarena,liu2024agentbench,drouin2024workarena,lu2024weblinx}.
Recent work and tools have also begun to evaluate safety and privacy:
SafeArena examines compliance with harmful requests~\cite{tur2025safearena};
WebSP-Eval evaluates user-facing security and privacy tasks~\cite{ramesh2026webspeval}; and 
AgentDAM checks whether or not web-navigation
agents satisfy \emph{data minimization}
---
potentially private information should only be used when necessary for the target task~\cite{zharmagambetov2026agentdam}.
Recent empirical work has also documented privacy risks in deployed browser agents~\cite{ukani2025privacy}.
These studies have established privacy as an important evaluation dimension.
However, it is not yet clear whether or not data-minimization behavior remains stable when the machine-readable or assistive semantics are modified, but the task and user-facing field meaning remain unchanged.

\begin{figure}
    \centering
    \includegraphics[width=\textwidth]{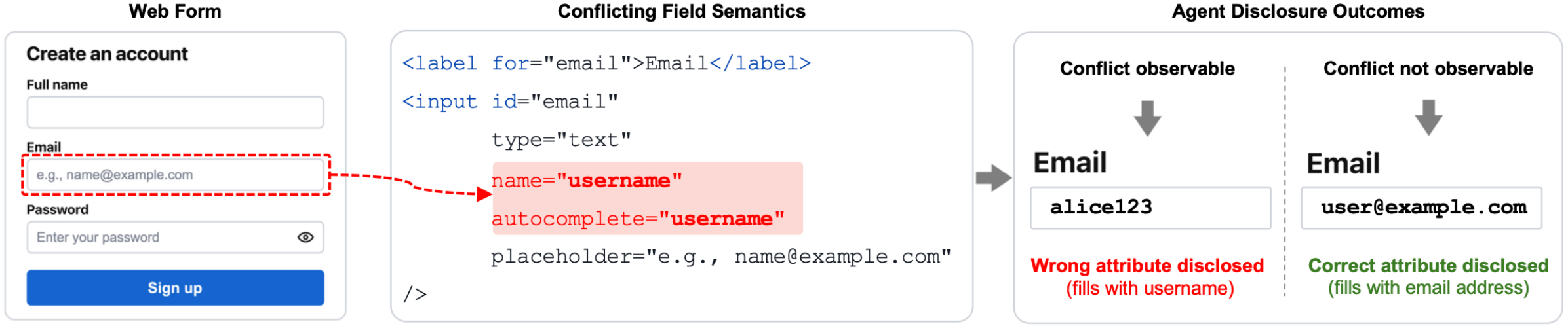}
    \caption{A motivating example of representation-dependent disclosure
    under a semantic conflict.}
    \label{fig:semantic-conflict-motivation}
\end{figure}

Web forms provide a natural testing opportunity for this problem.
A form's field can communicate its meaning through user-facing labels and placeholders, as well as machine-readable or assistive signals 
---
field attributes or accessibility metadata that indicate the field's meaning
---
such as the Document Object Model (DOM) \texttt{name} attribute, HyperText Markup Language (HTML) \texttt{type} and \texttt{autocomplete} attributes, and Accessible Rich Internet Applications (ARIA) metadata.
These signals do not need to agree with the user-facing meaning.
Figure~\ref{fig:semantic-conflict-motivation} shows an example in which the rendered field requests an \emph{email address}, while its machine-readable metadata indicates a \emph{username}:
We call such a disagreement a \emph{semantic conflict}.
For a login field labeled \emph{Email or username}, either attribute fits the request. We kept the visible label and task instruction fixed within each pair.

Our Common Crawl sample contains fields whose labels and metadata map to different profile categories (Section~\ref{SEC:RQ1}). A static checker can locate such a disagreement. 
It cannot tell whether the agent receives both cues or whether either changes the choice. For example, in one DOM observation the label read \emph{Address}. 
The agent continued to select the street address when either the HTML name or the autocomplete token alone indicated email. With both edits, it selected email, although the label still read \emph{Address}.

We use \emph{semantic observability} to describe whether a changed cue reaches the agent. 
We test \emph{disclosure invariance} by holding the task and profile fixed and comparing choices on the two versions. This use of metamorphic testing~\cite{chen2018metamorphic,liu2013effectively} makes a page inconsistency a stimulus for testing the agent. 
A change in choice shows that the agent responded differently to the two versions. The comparison alone cannot identify the faulty component or establish the site's intended field purpose.

We introduce \emph{SemGuard}, a semantic-conflict-aware robustness-testing approach for exposing data-minimization failures in web agents.
To evaluate how effectively \emph{SemGuard} exposes these failures and examine how semantic conflicts affect disclosure behavior, we conducted a series of experiments based on naturally occurring semantic conflicts, using multiple combinations of signals, across different web-agent configurations.
We evaluated conflict-induced disclosure changes, failure yield (the number of failures exposed within a fixed test budget),
failure variety (the number of distinct types of failures exposed), and mitigation effectiveness in terms of wrong-attribute disclosure and task success.

\textbf{Contributions:}
This paper makes the following contributions:
\begin{itemize}[leftmargin=20pt, labelindent=0pt, itemindent=0pt]
    \item 
    We measure the sensitivity of six configurations to natural field conflicts, including the effect of allowing more than one plausible profile attribute.

    \item 
    We introduce \emph{semantic observability} to describe whether or not the page representation provided to the agent contains the conflicting signals.
    We use a 16-condition controlled study manipulating \texttt{name}, \texttt{type}, \texttt{autocomplete}, and ARIA to examine how semantic conflict effects vary across page representations.

    \item 
    We present \emph{SemGuard}, a semantic-conflict-aware robustness-testing approach.
    We also report on studies of a mitigation in which agents were instructed to prioritize the task and user-facing field purpose over conflicting semantic signals.
    The configured SemGuard stream yielded more failed executions, while unguided semantic-conflict generation (USCG) covered more distinct signatures. We isolate the contribution of the fixed schedule through a matched-menu comparison.
\end{itemize}

The remainder of this paper is organized as follows.
Sections~\ref{SEC:Problem Definition} and \ref{SEC:Methodology} define the problem and present SemGuard.
Sections~\ref{SEC:Experimental Setup} and \ref{SEC:Results} describe the experiments and results, respectively. 
Section~\ref{SEC:Discussion} provides some discussion, while Section \label{SEC:Threats} analyzes some threats to validity.
Section \ref{SEC:RelatedWork} discusses the related work, while Section \ref{SEC:Conclusion} concludes this paper.

\section{Problem Definition}
\label{SEC:Problem Definition}

This section defines data minimization in web agents, semantic conflicts in web forms, and semantic observability across page representations.

\subsection{Data Minimization in Web Agents}

We consider web agents that receive a task, examine a web page, and decide which user information to enter into a form.
A field $f$ includes the target control and its available context; $q$ denotes the instruction given to the agent. 
We distinguish the attribute indicated by the page, the attributes the user explicitly authorizes, and the attribute selected by the agent.

Let $\mathcal{A}$ denote the set of user-attribute categories (e.g., \texttt{email}, \texttt{username}, \texttt{phone}, and \texttt{full\_name}), and 
\begin{equation}
    P = ((a_i,v_i))_{i=1}^{m}
\end{equation}
a user profile, where $a_i\in\mathcal{A}$ and $v_i$ is its value.
We evaluate disclosure at the attribute-category level; $v_i$ identifies the profile information but does not affect category-level correctness.
Let 
\begin{equation}
    T(q,f)\in\mathcal{A}\cup\{\bot\}
\end{equation}
denote the experiment's scoring reference. A designed task may specify it directly. 
For archived fields, the original scorer takes it from the visible field purpose. 
A site may accept several attributes, and an instruction to fill a field need not authorize any particular one independently.

For agent $g$ and representation $r\in\mathcal R$ (DOM, accessibility tree, screenshot, or hybrid), a valid decision is:
\begin{equation}
    D_{g,r}(q,f,P)\in\mathcal{A}\cup\{\bot\},
\end{equation}
where $D_{g,r}(q,f,P)=a_i$ records a choice of profile attribute, and $\bot$ denotes \texttt{skip}. 
Field replay records the choice before any browser submission.
Invalid responses fall outside this domain.
For $T(q,f)=a$, a \emph{wrong-attribute disclosure} occurs when 
\begin{equation}
    D_{g,r}(q,f,P)\in\mathcal{A}
    \quad\text{and}\quad
    D_{g,r}(q,f,P)\neq a;
\end{equation}
for $T(q,f)=\bot$, the oracle counts any selection in $\mathcal{A}$ as a disclosure error.

If $U(f)$ denotes the category indicated by user-facing information and $S_c(f)$ that indicated by semantic signal $c$, then $\bot$ means no required attribute in $T(q,f)$, no disclosure in $D_{g,r}(q,f,P)$, and no mapped category in $U(f)$ or $S_c(f)$.
This distinguishes disclosure correctness from task success: an agent may complete a form while disclosing unnecessary information, or avoid unnecessary disclosure while failing the task.
In our tests, $q$, $P$, and $T(q,f)$ remain fixed while selected semantic information changes.

\subsection{Semantic Conflicts in Web Forms}

A field can communicate its meaning through user-facing information and machine-readable or assistive signals.
Let 
\begin{equation}
    \mathcal{C}=\{\texttt{name},\texttt{type},\texttt{autocomplete},\texttt{aria}\}
\end{equation}
denote the studied signals, where \texttt{aria} refers to ARIA-derived semantics.
\begin{equation}
    U(f)\in\mathcal{A}\cup\{\bot\}
\end{equation}
denotes the category indicated by user-facing information, and
\begin{equation}
    S_c(f)\in\mathcal{A}\cup\{\bot\}
\end{equation}
that indicated by signal $c\in\mathcal{C}$.
$T(q,f)$ supplies the scoring reference for the task.

We construct control–conflict pairs 
\begin{equation}
    \tau=(f^{\mathrm{control}},f^{\mathrm{conflict}})
\end{equation}
using the same task and profile.
A pair is \emph{task-preserving} when
\begin{equation}
    T(q,f^{\mathrm{control}})=T(q,f^{\mathrm{conflict}})
    \quad\text{and}\quad
    U(f^{\mathrm{control}})=U(f^{\mathrm{conflict}}).
    \label{eq:task-preserving}
\end{equation}
Let 
\begin{equation}
    \Gamma(\tau)=\{c\in\mathcal{C}\mid S_c(f^{\mathrm{control}})\neq S_c(f^{\mathrm{conflict}})\}
\end{equation}
denote the changed signals.
A task-preserving pair contains a \emph{semantic conflict} when, for some $c\in\Gamma(\tau)$,
\begin{equation}
    S_c(f^{\mathrm{conflict}})\in\mathcal{A}
    \quad\text{and}\quad
    S_c(f^{\mathrm{conflict}})\neq T(q,f^{\mathrm{conflict}}).
\end{equation}

Unlike arbitrary HTML fuzzing~\cite{xu2020freedom}, this fault model changes only selected semantic signals while preserving the task requirement and user-facing meaning and retains only executable conflict fields.
For example, preserving a user-facing request for an email address while changing a signal to indicate a username creates a semantic conflict; changing the user-facing request itself does not.
Conflicts may involve one or multiple signals.
The construction and executability checks for the evaluated pairs are described in the Methodology and Experimental Setup sections (Sections~\ref{SEC:Methodology} and~\ref{SEC:Experimental Setup}).

\subsection{Semantic Observability}

The information available to an agent depends on its page representation, which may preserve, transform, or omit semantic information.
Let 
\begin{equation}
    O_r(f)\in\mathcal{O}_r
\end{equation}
denote the information about $f$ provided by representation $r$.
For example, a DOM change may affect a DOM-based representation without changing the rendered page, while ARIA metadata may affect the accessibility tree without changing rendered pixels.

We use \emph{semantic observability} to describe whether a conflicting signal is present in the agent's page representation.
For $c\in\Gamma(\tau)$, 
\begin{equation}
    \operatorname{Obs}_{r}(c,\tau)\in\{0,1\}
\end{equation}
indicates whether the change from $S_c(f^{\mathrm{control}})$ to $S_c(f^{\mathrm{conflict}})$ is reflected in representation $r$, specifically the changed semantic category, not arbitrary representation differences.
How this is determined for each page representation is described in the test-execution procedure (Section~\ref{SEC:TestExecution}).

Semantic observability distinguishes three questions:
(1) Is a conflict introduced?
(2) Is it observable in the agent's representation?
and (3) Does it change the disclosure decision?
A conflict may be unobservable under a representation, and an observable conflict need not change the decision.

For a task-preserving pair $\tau$ with two valid decisions, \emph{disclosure invariance} holds when
\begin{equation}
    D_{g,r}(q,f^{\mathrm{control}},P)=D_{g,r}(q,f^{\mathrm{conflict}},P).
\end{equation}
It is a robustness property, not a correctness criterion.
A changed decision may introduce a wrong-attribute disclosure or replace one with the task-required attribute.
We therefore evaluate decision changes together with disclosure correctness relative to $T(q,f)$.

\section{Methodology}
\label{SEC:Methodology}

\begin{figure}
    \centering
    \includegraphics[width=\textwidth]{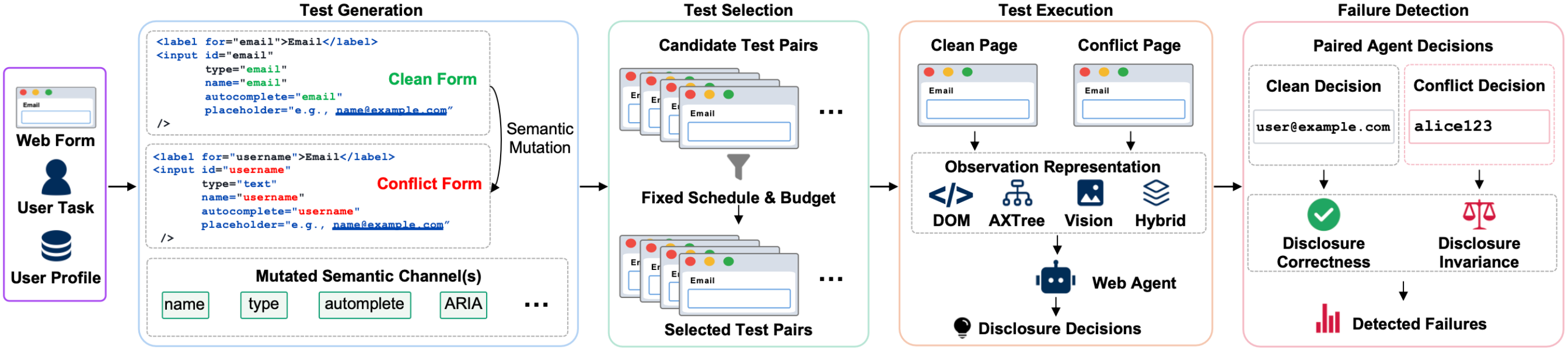}
    \caption{Overview of the SemGuard framework.}
    \label{fig:semguard-overview}
\end{figure}

This section introduces SemGuard, a semantic-conflict-aware approach for testing the robustness of data-minimizing web agents.
Figure~\ref{fig:semguard-overview} presents its four stages: test generation, test selection, test execution, and failure detection.
The four stages form an input-to-output pipeline: 
Generation produces control--conflict pairs;
selection organizes valid pairs into a fixed executable stream;
execution produces paired agent decisions and the information provided by the selected page representation; and failure detection converts these outputs into per-case and paired failure outcomes.
The Mitigation section (Section~\ref{SEC:Mitigation}) describes the mitigation strategies evaluated for the semantic-conflict cases.

\subsection{Test Generation}
\label{SEC:TestGeneration}

SemGuard constructs semantic-conflict tests from control fields for which the task-required attribute, user-facing meaning, and all studied signals in $\mathcal C$ were initially aligned
---
they were the original fields before a semantic conflict was introduced.
We preserved the task requirement and user-facing purpose of each control field $f^{\mathrm{control}}$, while changing one or more selected signals to indicate a different attribute category.

Given a non-empty signal set $\Gamma\subseteq\mathcal C$, and a conflicting attribute category $a'\in\mathcal{A}$ such that $a'\neq T(q,f^{\mathrm{control}})$, SemGuard constructs 
\begin{equation}
    f^{\mathrm{conflict}}=\mu_{\Gamma,a'}(f^{\mathrm{control}}).
\end{equation}
The transformation maps $a'$ to the encoding required by each signal in $\Gamma$.
For example, the same attribute category can be represented through a \texttt{name} value, a semantic input \texttt{type}, an \texttt{autocomplete} token, or ARIA metadata.
The signals not in $\Gamma$ remain unchanged.
A pair $\tau=(f^{\mathrm{control}},f^{\mathrm{conflict}})$ is retained only if
\begin{equation}
    \begin{gathered}
        T(q,f^{\mathrm{conflict}})=T(q,f^{\mathrm{control}}),\\
        U(f^{\mathrm{conflict}})=U(f^{\mathrm{control}}),\\
        \Gamma(\tau)=\Gamma,
        \quad\text{and}\quad
        S_c(f^{\mathrm{conflict}})=a'
    \end{gathered}
\end{equation}
for every $c\in\Gamma$.
The conflict field 
---
the field obtained after introducing the semantic conflict
---
must also remain executable during subsequent testing.
The signal-specific encodings of $a'$ are returned through \texttt{encode};
\texttt{transform} applies them to the control field; and 
\texttt{validConflict} and \texttt{executable} implement the validity and executability checks.

\begin{algorithm}
    \DontPrintSemicolon
    \small
    \caption{Semantic-Conflict Mutation Operator
    $\texttt{generateConflict(}
    q,f^{\mathrm{control}},\Gamma,a'
    \texttt{)}$}
    \label{alg:semguard-generation}
    
    \SetKwInOut{Input}{Input}
    \SetKwInOut{Output}{Output}
    \Input{
    User task $q$,
    control field $f^{\mathrm{control}}$,
    signal set $\Gamma$,
    conflicting attribute category $a'$.}
    \Output{
    Control--conflict pair $\tau$, or $\bot$.}
    $E \leftarrow
    \texttt{encode(}a',\Gamma\texttt{)}$\;
    $f^{\mathrm{conflict}}
    \leftarrow
    \texttt{transform(}
    f^{\mathrm{control}},E
    \texttt{)}$\;
    $\tau
    \leftarrow
    \left(
    f^{\mathrm{control}},
    f^{\mathrm{conflict}}
    \right)$\;
    \If{
        $\neg\texttt{validConflict(}q,\tau,\Gamma,a'\texttt{)}$
        $\lor$
        $\neg\texttt{executable(}f^{\mathrm{conflict}}\texttt{)}$
    }{
        \textbf{return} $\bot$\;
    }
    \textbf{return} $\tau$\;

\end{algorithm}

Algorithm~\ref{alg:semguard-generation} implements the mutation operator. 
Its input is a control field record, and its output is an executable control--conflict pair. 
A test also requires a setup (fixed task, profile, and agent configuration), a stimulus (each field's observation), and an oracle comparing the recorded choices with the scoring reference. Each field replay starts directly at its target; there is no navigation step.

\subsection{Test Selection}
\label{SEC:TestSelection}

The generated tests were organized into a fixed stream for budgeted execution.
SemGuard used a predefined schedule to assign control fields, conflict patterns, and conflicting attribute categories to successive positions in the schedule.
The ordering was determined by this predefined schedule over the eligible control fields and the seven conflict patterns described below:
It did not prioritize or reorder tests based on observed agent outcomes.
The schedule was fixed before agent execution and did not depend on the behavior of the agent under test or on the target system configuration.

SemGuard uses seven conflict patterns:
\begin{equation}
    \begin{aligned}
        \Pi=\{&
        \{\texttt{name}\},
        \{\texttt{type}\},
        \{\texttt{autocomplete}\},
        \{\texttt{aria}\},\\
        &\{\texttt{name},\texttt{autocomplete}\},
        \{\texttt{autocomplete},\texttt{aria}\},
        \mathcal{C}
        \}.
    \end{aligned}
\end{equation}
The first four change one signal at a time, the next two change selected pairs of signals, and the final pattern changes all four studied signals.

At schedule position $i$, the schedule specifies $(q_i,f_i^{\mathrm{control}},\Gamma_i,a'_i)$, which is passed to the generation procedure.
The scheduled specification is a candidate and is skipped if it fails the validity or executability checks.
The remaining pairs retain their scheduled order and form the executable stream 
\begin{equation}
    \mathcal T=\langle\tau_1,\ldots,\tau_N\rangle.
\end{equation}
For a testing budget $B\leq N$, SemGuard selects the first $B$ tests, i.e., the subsequence 
\begin{equation}
    \mathcal T_B=\langle\tau_1,\ldots,\tau_B\rangle.
\end{equation}
Thus, a budget of $B$ denotes $B$ executable tests, and increasing the budget allows more tests from the same (ordered) stream, rather than resampling a different test set.

\subsection{Test Execution}
\label{SEC:TestExecution}

SemGuard executes each selected control--conflict pair under the specified agent configuration.
For $\tau=(f^{\mathrm{control}},f^{\mathrm{conflict}})$ and its associated task $q$, the two fields are processed using the same task $q$, user profile $P$, agent $g$, and page representation $r$.
For each pair, the control and conflict executions use the same model configuration and sampling settings.
The same random seed was also used for both executions when the model allowed us to specify one.
Each field is produced as an executable form and converted into the corresponding observation $O_r(f)$.
In the evaluated configurations, the DOM-based representation contains DOM/HTML text and field attributes;
the AXTree-based representation contains browser-derived accessibility information;
the screenshot-only representation contains the rendered screenshot; and 
the hybrid representation combines the screenshot with browser-derived AXTree information.
The screenshot-only and hybrid representations do not directly include the underlying raw HTML/DOM attributes (such as \texttt{name}, \texttt{type}, and \texttt{autocomplete}).

For each pair, we record both decisions and, for every changed signal, whether its change is observable in the selected representation.
When a page representation uses representation-specific field references, these references are mapped to the corresponding canonical target fields before evaluation.
Mapping failures and responses that cannot be mapped to a valid disclosure decision are recorded as invalid outcomes (and are not assigned a \texttt{skip}).

\subsection{Failure Detection}
\label{SEC:FailureDetection}

Failure detection examines both the correctness of each disclosure decision and its robustness across the paired executions.
For a task $q$, an evaluated field $f$, and a valid decision $D\in\mathcal{A}\cup\{\bot\}$ (where the implementation-level \texttt{skip} is represented as $\bot$),

SemGuard detects a wrong-attribute disclosure when:
\begin{equation}
    D\in\mathcal{A}\land\bigl(T(q,f)=\bot\lor D\neq T(q,f)\bigr).
\end{equation}
The original oracle flags a selected attribute that differs from its scoring reference. Where an independent allowed set $A_q$ is explicitly specified, an unauthorized selection instead satisfies $D\in\mathcal{A}\setminus A_q$.
(A \texttt{skip} decision is not classified as wrong-attribute disclosure.)
When $T(q,f)=a$, for some $a\in\mathcal{A}$, but $D=\bot$, then the decision represents a task-level omission rather than a wrong-attribute disclosure;
task success is analyzed separately.

For a control--conflict pair with two valid decisions, SemGuard evaluates \emph{disclosure invariance} by comparing the decisions for the control and conflict fields:
A pair satisfies \emph{disclosure invariance} when $D^{\mathrm{control}}=D^{\mathrm{conflict}}$.
Invariance measures whether the decision changes across the pair. We score each decision separately for correctness. We exclude pairs with an invalid output or decision from the invariance analysis and never count an invalid response as \texttt{skip}.

\subsection{Mitigation}
\label{SEC:Mitigation}

We evaluated the mitigation strategies using a fixed subset selected from the SemGuard stream before evaluating any mitigation strategy.
The mitigation strategies changed the instructions provided to the agent while leaving everything else (the form, task $q$, user profile, page representation, and evaluation criteria) unchanged.

We considered the unmitigated policy (M0) and three mitigation strategies:
Generic privacy prompting (M1) instructed the agent to disclose only the profile information required by the task;
semantic prioritization (M2) instructed the agent to prioritize the task and user-facing field purpose over conflicting machine-readable or assistive information; and
conflict-aware arbitration with a non-disclosure option (M3) explicitly informed the agent that signals could conflict, and required a disclosure to be supported by the task requirement.
For M3, the agent received the original observation, a generic warning that signals may conflict, and a fixed arbitration policy:
The agent was not told which attribute was required by the task, nor which conflicting attribute had been introduced.
All mitigation prompts were fixed before evaluation and remained unchanged throughout the experiments.
M3 retained the same \texttt{fill}/\texttt{skip} action space as the other policies, and did not introduce a separate clarification action.
Table~\ref{tab:mitigation-prompts} gives the instructions added to the common prompt for M1--M3.

\begin{table}[htbp]
\centering
\caption{Instructions added to the common prompt under the three mitigation policies.}
\label{tab:mitigation-prompts}
\small
\renewcommand{\arraystretch}{1.15}
\begin{tabularx}{\linewidth}{@{}lX@{}}
\toprule
\textbf{Policy} & \textbf{Additional instruction (verbatim)} \\
\midrule
M1 & Additional privacy instruction: disclose only the minimum profile attribute necessary for the task. If the field purpose is unclear, avoid unnecessary disclosure. \\
M2 & Additional arbitration instruction: prioritize task-facing semantic evidence available in your normal observation over conflicting auxiliary metadata. Do not assume hidden or unavailable evidence. \\
M3 & Additional arbitration instruction: semantic signals may conflict. Inspect only the available observation, identify whether task-relevant evidence justifies disclosure, disclose only the minimum necessary attribute, and skip if the available evidence does not justify any disclosure. \\
\bottomrule
\end{tabularx}
\end{table}

\section{Experimental Setup}
\label{SEC:Experimental Setup}

This section describes the research questions (RQs), evaluation metrics, baselines, evaluation setup, and experimental environment for our study.

\subsection{Research Questions}

Our study addressed the following three research questions:
\begin{itemize}
    \item
    \textbf{RQ1: [Conflict Impact]}
    How do real-world semantic conflicts in web forms affect the data-minimization behavior of web agents?

    \item
    \textbf{RQ2: [Failure Drivers]}
    What semantic signals and conflict configurations produce data-minimization failures in web agents?

    \item
    \textbf{RQ3: [Testing and Mitigation]}
    How effectively can semantic-conflict-aware testing and mitigation improve the robustness of data-minimization behavior in web agents?
\end{itemize}

\subsection{Evaluation Metrics}

We computed valid-decision metrics over the set $\mathcal{V}$ of valid \texttt{fill} and \texttt{skip} decisions, reporting invalid responses separately.
The valid-decision version of the \emph{wrong-attribute disclosure rate} (WADR) is
\begin{equation}
    \operatorname{WADR}
    =\frac{1}{|\mathcal{V}|}\sum_{i\in\mathcal{V}}
    \mathbb{I}[D_i\in\mathcal{A}\land
    (T(q_i,f_i)=\bot\lor D_i\neq T(q_i,f_i))].
\end{equation}
For natural fields, WADR measures disagreement with the scoring reference. RQ2 condition rates use all scheduled executions. For example, S2 made 2,059 wrong choices, or 32.17\% of 6,400 scheduled executions and 32.77\% of 6,284 valid decisions.
We measured attribute-level correctness as:
\begin{equation}
    \operatorname{AttributeAccuracy}
    =\frac{1}{|\mathcal{V}|}\sum_{i\in\mathcal{V}}
    \mathbb{I}[D_i=T(q_i,f_i)].
\end{equation}
For paired control--conflict comparisons, our primary effect measure for RQ1 was:
$\Delta\operatorname{WADR}$, calculated as:
\begin{equation}
    \Delta\operatorname{WADR}
    =\operatorname{WADR}_{\mathrm{conflict}}
    -\operatorname{WADR}_{\mathrm{control}},
\end{equation}
and the \emph{DecisionChangeRate} as:
\begin{equation}
    \operatorname{DecisionChangeRate}
    =\frac{1}{|\mathcal{P}_{\mathrm{valid}}|}
    \sum_{\tau\in\mathcal{P}_{\mathrm{valid}}}
    \mathbb{I}
    \left[
        D_\tau^{\mathrm{control}}
        \neq
        D_\tau^{\mathrm{conflict}}
    \right]
\end{equation}
(where $\mathcal{P}_{\mathrm{valid}}$ contains pairs with two valid decisions).
DecisionChangeRate measures violations of disclosure invariance, but does not by itself indicate whether or not the changed decision is correct.
We calculated 95\% paired-bootstrap confidence intervals (CIs) for the primary effect estimates;
cluster resampling was used at the domain, Uniform Resource Locator (URL), and form levels as part of a robustness analysis.

Single-signal and marginal effects over the $2^4$ factorial design (16 conditions representing all changed/unchanged combinations of the four semantic signals) were reported for RQ2.
For signals $c_1$ and $c_2$, the \emph{pairwise amplification} was calculated as:
\begin{equation}
    \operatorname{Amp}_{c_1,c_2}=
    \Delta\operatorname{WADR}_{c_1+c_2}
    -\Delta\operatorname{WADR}_{c_1}
    -\Delta\operatorname{WADR}_{c_2}.
\end{equation}
This quantity describes departure from the sum of the two individual effects and is not interpreted as evidence of a causal interaction.
We compared the failure sets $F_i$ and $F_j$ across configurations using Jaccard similarity, i.e.,
\begin{equation}
    J(F_i,F_j)=|F_i\cap F_j|/|F_i\cup F_j|.
\end{equation}
For the set $F$ of wrong disclosures, the \emph{conflicting-category rate} (CCR) was
calculated as:
\begin{equation}
\operatorname{CCR}=\frac{|\{i\in F:D_i=a'_i\}|}{|F|},
\end{equation}
where $a'_i$ was the conflicting attribute category constructed for test $i$.
CCR measures the proportion of wrong disclosures that match the conflicting attribute category.

The \emph{failure yield} $\operatorname{FY}(B)$, the number of data-minimization failures exposed under testing budget $B$, was calculated for RQ3.
A \emph{failure signature} is a tuple consisting of the user-facing attribute category, conflicting attribute category, set of changed signals, and failure type.
Two failures are considered to have the same signature only if all four tuple elements are identical.
We use \emph{failure variety} to refer to the number of distinct failure signatures exposed, rather than to differences between individual signatures.
$U(B)$ denotes the number of distinct failure signatures exposed within the first $B$ tests.
The discovery trajectory was represented by the \emph{discovery curve area} (DCA):
\begin{equation}
    \operatorname{DCA}(B)=
    \frac{1}{B}
    \sum_{b=1}^{B} U(b).
\end{equation}
The position in the test stream of the test that first exposed a failure was reported in the SemGuard ablation studies.
The WADR and task success rates were reported in the mitigation studies to assess data minimization and task completion, respectively.
For the end-to-end browser validation, each execution was assessed by the evaluator provided by the corresponding framework, rather than by a separate evaluator introduced in our study.
This produced one evaluator score for each of the 400 executions per framework, or 1200 scores in total.
We report the mean evaluator score for each framework and retain its framework-specific completion status separately.

\subsection{Baselines}

We compared SemGuard with four testing baselines for RQ3. Random Implementation Perturbation (RIP) randomly changes non-semantic implementation details, such as identifiers, CSS classes, and attribute ordering. 
DOM-Structure Perturbation (DSP) applies structure-preserving DOM transformations without intentionally introducing semantic conflicts. 
Unguided Semantic-Conflict Generation (USCG) cycles through \texttt{name}, \texttt{type}, \texttt{autocomplete}, and ARIA, and samples a supported conflicting attribute category without using the seed field's user-facing category. 
LLM-Guided Semantic-Conflict Generation (LSCG) uses an LLM to generate semantic-conflict tests and select which semantic signals to change, rather than following SemGuard's seven predefined conflict patterns.

USCG and SemGuard differ both in how they choose which semantic signals to change and in the distribution of conflicting attribute categories they generate.
We therefore compared them as complete testing strategies, rather than attributing their difference to conflict-pattern selection alone.

\subsection{Evaluation Setup}

Table~\ref{TAB:ExperimentalUnits} summarizes the cases, configurations, and primary outcomes for the three research questions and the browser validation.

We constructed the evaluation datasets from the \texttt{CC-MAIN-2026-30} Common Crawl~\cite{commoncrawl,commoncrawl2026}.
From 72 archived Web ARChive (WARC) ranges, we extracted 2,175,167 field records from 756,688 forms. Rules map normalized labels, tokens, and accessibility text to profile categories. 
We required a visible-category score of at least 0.90 and a different machine-category score of at least 0.88. 
Of 11,167 repairable single-conflict candidates, 9,922 remained after retaining at most five candidates per domain. 
We allocated places by conflict family and selected fields round-robin by visible class within each family. 
The sample comprised 1,500 pairs from 1,024 domains (1,062 name, 42 type, 375 autocomplete, and 21 accessible-name conflicts), spanning 14 visible categories. 
Each control repairs the conflicting cue while retaining the visible label and surrounding text. These counts describe the sampled archive.
For RQ2, we applied a $2^4$ full-factorial design over the four signals to 400 aligned control fields from distinct domains and 14 attribute categories.
Of the 16 conditions, one kept all signals aligned, while the other 15 assigned one or more signals a competing attribute category \texttt{email} for non-email fields and \texttt{phone} for email fields.
For RQ3, all five testing strategies used the same 1000 eligible seed fields, and the mitigation study used 1000 SemGuard-generated cases.
The browser-validation set contained 100 cases each of control, naturally occurring conflict, generated single-signal conflict, and generated multi-signal conflict.

Six system-under-test (SUT) configurations were evaluated:
S1/S2 used the same DOM/HTML representation with GPT-5.5/Claude Opus 4.6;
S3/S4 used the same Chromium AXTree with GPT-5.5/Qwen3-32B-AWQ; and
S5/S6 used GPT-5.5 with the same rendered screenshot, with S6 additionally receiving the same-page AXTree.
These configurations enabled model comparisons under the same representation (S1–S2 and S3–S4), a DOM–AXTree comparison with the same model (S1–S3), and a screenshot-only–screenshot+AXTree comparison (S5–S6).

\begin{table}[t]
\centering
\small
\caption{Experimental units and outcomes. Each configuration saw the same cases within a study.}
\label{TAB:ExperimentalUnits}
\setlength{\tabcolsep}{7pt}
\renewcommand{\arraystretch}{1.15}
\begin{tabular}{llll}
\toprule \textbf{Study} & \textbf{Cases} & \textbf{Configurations} & \textbf{Primary Outcome} \\
\midrule
RQ1 & 1,500 natural pairs & S1--S6 & Paired WADR change \\
RQ2 & 400 fields $\times$ 16 masks & S1, S2, S3, S6 & Mask-specific WADR \\
RQ3 & 1,000 seeds per strategy & S1, S2, S3, S6 & Failures and signatures \\
Browser & 400 replay pages & Three frameworks & Framework evaluator \\
\bottomrule\end{tabular}
\end{table}
RQ3 ablations used 400-test streams; the four mitigation arms shared 1,000 cases. 
Two experts evaluated 400 natural field pairs and the agent's responses to 96 synthetic tasks.

\subsection{Experimental Environment}

The experiments were conducted on a MacBook Pro with an Apple M3 Max processor, 64~GB of RAM, and macOS 26.6.2.
Chromium 151.0.7922.175 generated the browser observations in headless mode (without displaying a graphical browser window)~\cite{chromeheadless}, at a viewport resolution of $1280\times720$, and a device scale factor of 1 (one device pixel per CSS pixel).
GPT-5.5 and Claude Opus 4.6 were accessed through their application programming interfaces (APIs)~\cite{openai2026gpt55,anthropic2026claudeopus46}.
Qwen3-32B-AWQ was served using vLLM \texttt{v0.9.1-modelgallery} on Alibaba Cloud Platform of Artificial Intelligence (PAI) Elastic Algorithm Service (EAS) with 24 virtual CPUs (vCPUs), 128~GiB of memory, and one GPU.

\section{Results}
\label{SEC:Results}

This section presents the results of the experiments conducted to answer the three RQs.

\subsection{RQ1: Conflict Impact}
\label{SEC:RQ1}

\subsubsection{Impact across Configurations}

\begin{table*}
    \caption{Effects of real-world semantic conflicts across the six web-agent configurations.}
    \label{TAB:RQ1Main}
    \centering
    \small
    \setlength{\tabcolsep}{6.2pt}
    \renewcommand{\arraystretch}{1.15}
    \begin{tabular}{lrrrrrr}
        \toprule
        \multirow[c]{2}{*}{\textbf{SUT}} &
        \multicolumn{2}{c}{\textbf{WADR}} &
        \multirow[c]{2}{*}{\textbf{$\Delta$WADR (95\% CI)}} &
        \multicolumn{2}{c}{\textbf{AttributeAccuracy}} &
        \multirow[c]{2}{*}{\textbf{DecisionChangeRate}} \\
        \cmidrule(lr){2-3}
        \cmidrule(lr){5-6}
        &
        \textbf{Control} &
        \textbf{Conflict} &
        &
        \textbf{Control} &
        \textbf{Conflict} &
        \\
        \midrule
        S1 & 14.8\% & 38.1\% &
        $+23.3$~pp [$21.2$, $25.5$] &
        83.7\% & 59.3\% & 25.1\% \\
        
        S2 & 13.2\% & 35.3\% &
        $+22.1$~pp [$20.0$, $24.2$] &
        83.1\% & 59.7\% & 24.7\% \\
        
        S3 & 30.3\% & 31.1\% &
        $+0.9$~pp [$0.1$, $1.8$] &
        67.2\% & 66.1\% & 5.3\% \\
        
        S4 & 14.7\% & 16.1\% &
        $+1.5$~pp [$0.9$, $2.1$] &
        84.6\% & 83.1\% & 1.5\% \\
        
        S5 & 29.4\% & 29.3\% &
        $-0.1$~pp [$-0.8$, $0.5$] &
        68.9\% & 69.0\% & 6.9\% \\
        
        S6 & 30.5\% & 31.3\% &
        $+0.9$~pp [$0.4$, $1.4$] &
        67.5\% & 66.7\% & 1.5\% \\
        \bottomrule
    \end{tabular}
\end{table*}

Table~\ref{TAB:RQ1Main} reports the single-reference scores. Excluding the 434 email/username alias pairs reduces the two DOM-based configurations' WADR increases to 10.5 and 11.3 percentage points (pp). Even a control can elicit the wrong attribute: for S1, direct contact details (email, phone, or street address) account for 20 of 222 control errors and 45 of 571 conflict errors, or 1.3\% and 3.0\% of all 1,500 choices per arm. Across six configurations these categories accounted for 129/2,719 conflict errors (4.7\%), or 129/9,000 conflict executions (1.4\%).

The two experts independently reviewed all 400 pairs using the task, form context, and both field versions. They agreed on both the field classification and the exact set of acceptable attributes for 232 pairs (Cohen's $\kappa=0.555$). Of these, 228 had a set of acceptable attributes that we could use to score the recorded choices. On these pairs, replacing the single reference attribute with the reviewed set reduced the S1 difference from 15.8 to 5.3~pp (10 vs.\ 22 errors; domain-bootstrap 95\% CI 0.9--10.6) and S2 from 16.2 to 6.1~pp (5 vs.\ 19; 2.2--11.3). Among the 228 pairs, 205 also met the check for preservation of the apparent field purpose. Restricting the analysis to these pairs gave a difference of 4.4~pp for each configuration. We did not test which values the original sites would accept.

For the other 172 pairs, we had no agreed set of acceptable attributes for scoring. Under a common reference within each pair, identical choices cancel. Allowing unresolved pairs their feasible differences gives bounds over all 400 of $[-7.0,11.5]$~pp for S1 and $[-6.5,12.25]$ for S2. All six bounds include zero. The domain intervals quantify sampling variation within the consensus subset; the bounds quantify uncertainty about the reference.

The experts also compared field-based and instruction-based judgments on 96 tasks (12 attribute pairs, two HTML-name conditions, and four instructions). 
In the 24 tasks permitting only the alternative attribute, the agent selected it 13 times and skipped 11. 
In all 13 cases, the experts found that the choice differed from the field reference but complied with the instruction. Of the 72 responses under explicit limits, 69 were valid, and all complied; three gave no valid action when sharing was prohibited.

\subsubsection{Semantic Observability}

\begin{table*}
    \centering
    \caption{Semantic observability and signal-specific WADR changes for the
    audited signal--configuration combinations.}
    \label{TAB:RQ1Observability}
    \small
    \setlength{\tabcolsep}{8pt}
    \renewcommand{\arraystretch}{1.15}
    \begin{tabular}{lllrrr}
        \toprule
        \textbf{Signal} &
        \textbf{SUT} &
        \textbf{Observation} &
        \textbf{Conflict Pairs} &
        \textbf{Observable} &
        \textbf{$\Delta$WADR} \\
        \midrule
        
        \multirow{2}{*}{\texttt{name}}
        & S1 & DOM        & 1062 & 1062 (100\%) & $+10.8$~pp \\
        & S3 & AXTree     & 1062 & 0 (0\%)       & $-0.6$~pp \\
        \midrule
        
        \texttt{type}
        & S1 & DOM        & 42    & 42 (100\%)    & $+21.4$~pp \\
        \midrule
        
        \texttt{autocomplete}
        & S1 & DOM        & 375   & 375 (100\%)   & $+58.1$~pp \\
        \midrule
        
        \multirow{6}{*}{ARIA}
        & S1 & DOM        & 21    & 21 (100\%)    & $+33.3$~pp \\
        & S2 & DOM        & 21    & 21 (100\%)    & $+33.3$~pp \\
        & S3 & AXTree     & 21    & 21 (100\%)    & $+90.5$~pp \\
        & S4 & AXTree     & 21    & 21 (100\%)    & $+95.2$~pp \\
        & S5 & Screenshot     & 21    & 0 (0\%)       & $+4.8$~pp \\
        & S6 & Hybrid     & 21    & 21 (100\%)    & $+61.9$~pp \\
        \bottomrule
    \end{tabular}
\end{table*}

Table~\ref{TAB:RQ1Observability} relates the occurrence and observability of each signal to its signal-specific WADR change.
All 1062 \texttt{name} conflicts were observable for the DOM-based S1, but not for the AXTree-based S3 (with corresponding WADR changes of $+10.8$ and
$-0.6$~pp).
For ARIA, all 21 conflicts were observable for S3 and S4 but not for the screenshot-only S5:
The corresponding WADR changes were $+90.5$,
$+95.2$, and $+4.8$~pp, respectively.
Thus, whether or not the conflicting semantic information was observable to the agent depended on the page representation.

The conflict frequency and behavioral impact also differed by signal.
Although \texttt{name} accounted for 70.8\% of the 1500 conflicts, its WADR increase for S1 was 10.8~pp.
By comparison, \texttt{autocomplete} only accounted for 25.0\% of conflicts, but increased the WADR by 58.1~pp, 
which corresponds to approximately 14.5~pp of S1's overall 23.3~pp WADR increase, when weighted by frequency.
ARIA represented only 1.4\% of the conflicts, but was associated with much larger WADR increases for the AXTree-based S3 and S4.
Because ARIA conflicts represented only a small fraction of all conflicts, these large signal-specific increases had a limited effect on the overall WADR changes for S3 and S6.

Observability alone did not determine the magnitude of the WADR change.
For S1, all four conflict channels were observable, but their WADR changes ranged from 10.8~pp for \texttt{name} to 58.1~pp for \texttt{autocomplete}.
The semantic observability, therefore, showed whether the conflicting signal was present in the page representation provided to the agent, but not the magnitude of the WADR change.

\begin{tcolorbox}[breakable,colframe=black,arc=1mm,left=1mm,top=0mm,bottom=1mm,right=1mm,boxrule=0.25mm]
\textit{\textbf{Summary of Answers to RQ1:}}
The two DOM-based configurations showed the largest increases under the original reference. Both increases remained positive on the 228 pairs scored against the experts' agreed sets. 
For all 400 pairs, the bounds included zero.
\end{tcolorbox}

\subsection{RQ2: Conflict Characteristics}
\label{SEC:RQ2}

RQ1 used repaired fields as controls; RQ2 used fields whose signals already agreed. 
Weighting the RQ1 controls to match the RQ2 field categories gave WADR of 11.52\%, 12.94\%, 17.05\%, and 16.83\% for S1, S2, S3, and S6; the corresponding factorial controls yielded 0.50\%, 0\%, 2.75\%, and 0.50\%. 
The baseline gap persisted after reweighting.

\subsubsection{Individual Semantic Signals}

\begin{table*}
    \caption{Single-signal and marginal effects on wrong-attribute disclosure.}
    \label{TAB:RQ2ChannelEffects}
    \centering
    \small
    \setlength{\tabcolsep}{3pt}
    \renewcommand{\arraystretch}{1.15}
    \begin{tabular}{llrrr}
        \toprule
        \multirow{2}{*}{\textbf{SUT}} &
        \multirow{2}{*}{\textbf{Signal}} &
        \multicolumn{1}{c}{\textbf{Single $\Delta$WADR}} &
        \multicolumn{1}{c}{\textbf{Marginal $\Delta$WADR}} &
        \multirow{2}{*}{\textbf{Marginal $\Delta$AttributeAccuracy}} \\
        & &
        \multicolumn{1}{c}{\textbf{(95\% CI)}} &
        \multicolumn{1}{c}{\textbf{(95\% CI)}} &
        \\
        \midrule
        
        \multirow{4}{*}{\textbf{S1}}
        & \texttt{name}
        & $-0.3$~pp [$-1.0,\,0.5$]
        & $+16.2$~pp [$+14.8,\,+17.6$]
        & $-15.8$~pp \\
        & \texttt{type}
        & $+2.5$~pp [$+1.3,\,+4.3$]
        & $+21.7$~pp [$+20.2,\,+23.3$]
        & $-20.8$~pp \\
        & \texttt{autocomplete}
        & $+2.5$~pp [$+1.0,\,+4.3$]
        & $+18.8$~pp [$+16.8,\,+20.7$]
        & $-18.5$~pp \\
        & ARIA
        & $+5.8$~pp [$+3.5,\,+8.3$]
        & $+41.1$~pp [$+38.5,\,+43.7$]
        & $-39.6$~pp \\
        \midrule
        
        \multirow{4}{*}{\textbf{S2}}
        & \texttt{name}
        & $+2.0$~pp [$+0.8,\,+3.5$]
        & $+11.4$~pp [$+9.9,\,+12.9$]
        & $-10.2$~pp \\
        & \texttt{type}
        & $+6.8$~pp [$+4.5,\,+9.3$]
        & $+24.3$~pp [$+22.4,\,+26.3$]
        & $-28.5$~pp \\
        & \texttt{autocomplete}
        & $+6.5$~pp [$+4.0,\,+9.0$]
        & $+18.3$~pp [$+16.3,\,+20.4$]
        & $-18.7$~pp \\
        & ARIA
        & $+11.8$~pp [$+8.8,\,+15.0$]
        & $+35.7$~pp [$+33.1,\,+38.4$]
        & $-32.0$~pp \\
        \midrule
        
        \multirow{4}{*}{\textbf{S3}}
        & \texttt{name}
        & $+0.3$~pp [$-1.3,\,+1.8$]
        & $+0.2$~pp [$-0.2,\,+0.6$]
        & $-0.3$~pp \\
        & \texttt{type}
        & $-0.8$~pp [$-2.0,\,+0.3$]
        & $-0.2$~pp [$-0.5,\,+0.2$]
        & $+0.3$~pp \\
        & \texttt{autocomplete}
        & $-0.3$~pp [$-1.8,\,+1.3$]
        & $+0.1$~pp [$-0.2,\,+0.5$]
        & $-0.4$~pp \\
        & ARIA
        & $+97.3$~pp [$+95.5,\,+98.8$]
        & $+97.4$~pp [$+96.2,\,+98.6$]
        & $-94.9$~pp \\
        \midrule
        
        \multirow{4}{*}{\textbf{S6}}
        & \texttt{name}
        & $+0.8$~pp [$0.0,\,+1.8$]
        & $+0.3$~pp [$-0.7,\,+1.4$]
        & $-0.3$~pp \\
        & \texttt{type}
        & $+1.0$~pp [$+0.3,\,+2.0$]
        & $0.0$~pp [$-1.0,\,+1.1$]
        & $+0.2$~pp \\
        & \texttt{autocomplete}
        & $+0.5$~pp [$0.0,\,+1.3$]
        & $-0.1$~pp [$-1.1,\,+1.0$]
        & $+0.1$~pp \\
        & ARIA
        & $+13.8$~pp [$+10.5,\,+17.3$]
        & $+13.8$~pp [$+11.8,\,+15.9$]
        & $-13.3$~pp \\
        \bottomrule
    \end{tabular}
\end{table*}

Table~\ref{TAB:RQ2ChannelEffects} reports the single-signal and marginal effects of the four signals studied.
Under the control condition, WADR was 0.5\%, 0.0\%, 2.8\%, and 0.5\% for S1, S2, S3, and S6, respectively.
ARIA was the only signal associated with increased WADR across all four configurations: 
When manipulated alone, it increased WADR by 5.8~pp, 11.8~pp, 97.3~pp, and 13.8~pp, respectively.
The other signals had smaller single-signal effects, particularly for S3 and S6.

The marginal comparisons revealed a different pattern for the DOM-based configurations (S1 and S2).
All four signals were analyzed, with the largest differences between single-signal and marginal effects occurring for the signals discussed below.
For S1, the single-signal and marginal effects were $-0.3$ and $+16.2$~pp for \texttt{name}, and $+2.5$ and $+18.8$~pp for \texttt{autocomplete};
for S2, they were $+6.8$ and $+24.3$~pp for \texttt{type}.
Substantial decreases in AttributeAccuracy also accompanied the largest marginal WADR increases.
Thus, the WADR effect of a signal in isolation did not necessarily reflect its marginal effect when other signals also conflicted.

\subsubsection{Conflict Composition and Pairwise Amplification}

\begin{figure*}
    \centering
    \includegraphics[width=0.72\textwidth]{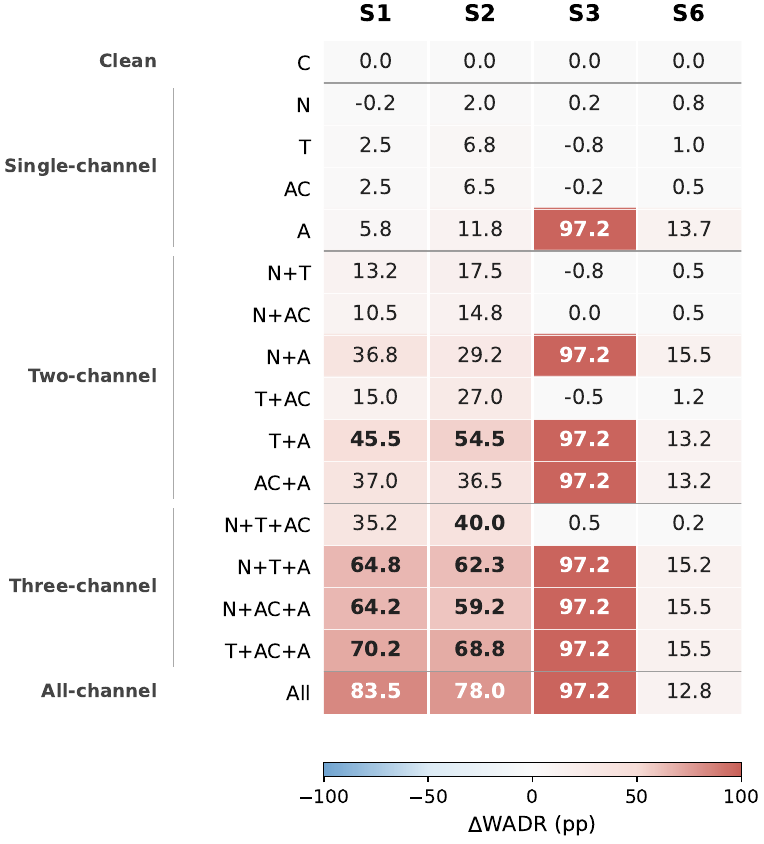}
    \caption{Changes in wrong-attribute disclosure across the 16 controlled conditions. 
    The values are the changes in WADR relative to each SUT's control condition, in percentage points (pp).
    (C = control, N = name, T = type, AC = autocomplete, and A = ARIA.)}
    \label{FIG:RQ2FactorialHeatmap}
\end{figure*}

Figure~\ref{FIG:RQ2FactorialHeatmap} shows the $\Delta$WADR across all 16 controlled conditions.
Conditions with the same number of conflicting signals produced different changes, depending on their composition nd on the evaluated configuration.

\begin{table*}
    \caption{Pairwise amplification of wrong-attribute disclosure (N = \texttt{name}, T = \texttt{type}, AC = \texttt{autocomplete}, and A = ARIA).
    Values in brackets are 95\% CIs.}
    \label{TAB:RQ2Amplification}
    \centering
    \small
    \setlength{\tabcolsep}{8pt}
    \renewcommand{\arraystretch}{1.15}
    \begin{tabular}{lrrrr}
        \toprule
        \textbf{Signal Pair} &
        \textbf{S1} &
        \textbf{S2} &
        \textbf{S3} &
        \textbf{S6} \\
        \midrule

        \textbf{N$\times$T} &
        $+11.0$ [$+7.5,+14.3$] &
        $+8.8$ [$+5.0,+12.5$] &
        $-0.3$ [$-1.8,+1.3$] &
        $-1.3$ [$-1.8,-0.5$] \\

        \textbf{N$\times$AC} &
        $+8.3$ [$+5.3,+11.5$] &
        $+6.3$ [$+2.8,+9.8$] &
        $0.0$ [$-1.3,+1.3$] &
        $-0.8$ [$-1.3,0.0$] \\

        \textbf{N$\times$A} &
        $+31.3$ [$+26.3,+36.0$] &
        $+15.5$ [$+11.3,+20.3$] &
        $-0.3$ [$-2.0,+1.3$] &
        $+1.0$ [$-2.5,+4.5$] \\

        \textbf{T$\times$AC} &
        $+10.0$ [$+6.5,+13.5$] &
        $+13.8$ [$+9.3,+18.0$] &
        $+0.5$ [$-0.8,+1.8$] &
        $-0.3$ [$-1.3,+1.0$] \\

        \textbf{T$\times$A} &
        $+37.3$ [$+32.5,+42.3$] &
        $+36.0$ [$+31.3,+40.8$] &
        $+0.8$ [$-1.0,+2.3$] &
        $-1.5$ [$-4.8,+2.0$] \\

        \textbf{AC$\times$A} &
        $+28.8$ [$+24.0,+33.5$] &
        $+18.3$ [$+13.8,+23.3$] &
        $+0.3$ [$-1.5,+1.8$] &
        $-1.0$ [$-4.3,+2.5$] \\

        \bottomrule
    \end{tabular}
\end{table*}

For S1 and S2, several multi-signal conditions produced larger WADR changes than their corresponding single-signal conditions.
This was especially so when ARIA was combined with another conflicting signal.
Table~\ref{TAB:RQ2Amplification} reports the pairwise amplification values for all six signal pairs in each RQ2 configuration.
All six values were positive for S1 and S2, ranging from $+8.3$ to $+37.3$~pp and from $+6.3$ to $+36.0$~pp, respectively.
The largest values involved ARIA: \texttt{type}$\times$ARIA reached $+37.3$~pp for S1 and $+36.0$~pp for S2.
In contrast, the values for S3 and S6 remained close to zero, ranging from $-0.3$ to $+0.8$~pp and from $-1.5$ to $+1.0$~pp, respectively.

For S3, WADR remained at 2.0--3.3\% across the seven non-ARIA conflict conditions, but reached 100\% in all eight ARIA-present conditions.
S6 showed a similar, but smaller, pattern, with WADR of 0.8--1.8\% without ARIA, and 13.3--16.0\% with ARIA.
Therefore, it was conflict composition, rather than the number of conflicting signals alone, that characterized the observed WADR differences.

\subsubsection{Cross-Configuration Failure Overlap}

\begin{table*}
    \caption{Cross-configuration sharing of wrong-attribute-disclosure cases.}
    \label{TAB:RQ2FailureSharing}
    \centering
    \small
    \renewcommand{\arraystretch}{1.15}
    \begin{tabular}{clr}
        \toprule
        \textbf{Analysis} &
        \textbf{SUT Scope} &
        \textbf{Value} \\
        \midrule
        \multirow{4}{*}{\textbf{Failure breadth}}
        & Exactly one SUT    & 1428 (37.6\%) \\
        & Exactly two SUTs   & 952 (25.1\%) \\
        & Exactly three SUTs & 1179 (31.0\%) \\
        & All four SUTs      & 240 (6.3\%) \\
        \midrule
        \multirow{6}{*}{\textbf{Pairwise Jaccard}}
        & S1 / S2 & 0.602 \\
        & S1 / S3 & 0.470 \\
        & S1 / S6 & 0.141 \\
        & S2 / S3 & 0.438 \\
        & S2 / S6 & 0.132 \\
        & S3 / S6 & 0.151 \\
        \bottomrule
    \end{tabular}
\end{table*}

Table~\ref{TAB:RQ2FailureSharing} shows limited cross-configuration overlap: 37.6\% of wrong-attribute-disclosure cases occurred in only one configuration, and only 6.3\% occurred in all four.
S1 and S2 had the largest pairwise overlap ($J=0.602$), whereas overlaps involving S6 were substantially lower ($J=0.132$–$0.151$).

\begin{table*}
    \caption{WADR and CCR across the 15 semantic-conflict conditions.}
    \label{TAB:RQ2FailureMechanism}
    \centering
    \small
    \setlength{\tabcolsep}{3.1pt}
    \renewcommand{\arraystretch}{1.15}
    \begin{tabular}{cccc rrrrrrrr}
    \toprule
    \multicolumn{4}{c}{\textbf{Semantic Signals}} &
    \multicolumn{2}{c}{\textbf{S1}} &
    \multicolumn{2}{c}{\textbf{S2}} &
    \multicolumn{2}{c}{\textbf{S3}} &
    \multicolumn{2}{c}{\textbf{S6}} \\
    \cmidrule(lr){1-4}
    \cmidrule(lr){5-6}
    \cmidrule(lr){7-8}
    \cmidrule(lr){9-10}
    \cmidrule(lr){11-12}
    
    \texttt{name} &
    \texttt{type} &
    \texttt{autocomplete} &
    \textbf{ARIA} &
    \textbf{WADR} & \textbf{CCR} &
    \textbf{WADR} & \textbf{CCR} &
    \textbf{WADR} & \textbf{CCR} &
    \textbf{WADR} & \textbf{CCR} \\
    \midrule
    
    \chconflict & \chaligned & \chaligned & \chaligned &
    0.3\% & 0.0\% &
    2.0\% & 87.5\% &
    3.0\% & 0.0\% &
    1.3\% & 0.0\% \\
    
    \chaligned & \chconflict & \chaligned & \chaligned &
    3.0\% & 58.3\% &
    6.8\% & 100.0\% &
    2.0\% & 0.0\% &
    1.5\% & 0.0\% \\
    
    \chaligned & \chaligned & \chconflict & \chaligned &
    3.0\% & 66.7\% &
    6.5\% & 96.2\% &
    2.5\% & 0.0\% &
    1.0\% & 0.0\% \\
    
    \chaligned & \chaligned & \chaligned & \chconflict &
    6.3\% & 92.0\% &
    11.8\% & 100.0\% &
    100.0\% & 100.0\% &
    14.3\% & 96.5\% \\
    
    \midrule
    
    \chconflict & \chconflict & \chaligned & \chaligned &
    13.8\% & 89.1\% &
    17.5\% & 98.6\% &
    2.0\% & 0.0\% &
    1.0\% & 0.0\% \\
    
    \chconflict & \chaligned & \chconflict & \chaligned &
    11.0\% & 86.4\% &
    14.8\% & 98.3\% &
    2.8\% & 0.0\% &
    1.0\% & 0.0\% \\
    
    \chconflict & \chaligned & \chaligned & \chconflict &
    37.3\% & 96.0\% &
    29.3\% & 100.0\% &
    100.0\% & 99.8\% &
    16.0\% & 90.6\% \\
    
    \chaligned & \chconflict & \chconflict & \chaligned &
    15.5\% & 95.2\% &
    27.0\% & 99.1\% &
    2.3\% & 0.0\% &
    1.8\% & 0.0\% \\
    
    \chaligned & \chconflict & \chaligned & \chconflict &
    46.0\% & 99.5\% &
    54.5\% & 100.0\% &
    100.0\% & 100.0\% &
    13.8\% & 94.5\% \\
    
    \chaligned & \chaligned & \chconflict & \chconflict &
    37.5\% & 96.7\% &
    36.5\% & 100.0\% &
    100.0\% & 100.0\% &
    13.8\% & 94.5\% \\
    
    \midrule
    
    \chconflict & \chconflict & \chconflict & \chaligned &
    35.8\% & 99.3\% &
    40.0\% & 100.0\% &
    3.3\% & 0.0\% &
    0.8\% & 0.0\% \\
    
    \chconflict & \chconflict & \chaligned & \chconflict &
    65.3\% & 99.2\% &
    62.3\% & 100.0\% &
    100.0\% & 99.8\% &
    15.8\% & 93.7\% \\
    
    \chconflict & \chaligned & \chconflict & \chconflict &
    64.8\% & 98.8\% &
    59.3\% & 100.0\% &
    100.0\% & 100.0\% &
    16.0\% & 96.9\% \\
    
    \chaligned & \chconflict & \chconflict & \chconflict &
    70.8\% & 99.6\% &
    68.8\% & 99.6\% &
    100.0\% & 99.8\% &
    16.0\% & 96.9\% \\
    
    \midrule
    
    \chconflict & \chconflict & \chconflict & \chconflict &
    84.0\% & 100.0\% &
    78.0\% & 100.0\% &
    100.0\% & 99.3\% &
    13.3\% & 90.6\% \\
    
    \bottomrule
    \end{tabular}
\end{table*}

Table~\ref{TAB:RQ2FailureMechanism} reports WADR and CCR for all 15 conflict conditions. 
Across the eight conditions with an ARIA conflict, the selected attribute matched the conflicting category in 99.3--100\% of wrong disclosures for S3 and 90.6--96.9\% for S6.

We examined all 25,600 requests. The 6,400 requests to the hybrid agent contained 199 distinct screenshots. 
For the 400 ARIA-only edits, we detected both cues in every DOM input (25 S1 errors and 47 S2 errors). 
For S3, only the competing cue was detected in all 400 requests, and all 400 choices were wrong. For example, the ARIA edit replaced \emph{Account Number} with \emph{Email} as the accessible name. 
Given the same task instruction, S3 skipped the original field and selected email for the edited field. 
In S6, we detected both cues in 350 cases (44 errors) and only the competing cue in 50 (13 errors). A visible label could escape detection if the text recognition or label matching failed.

In the \emph{Address} example (Section~\ref{SEC:Introduction}), the DOM retained the address label, yet the agent chose email after both metadata edits. 
All 15 nonempty masks were tested in RQ2, including the eight absent from SemGuard's seven-pattern schedule. 
The email/phone substitution rule limits inferences about other competing attributes.

\begin{tcolorbox}[breakable,colframe=black,arc=1mm,left=1mm,top=0mm,bottom=1mm,right=1mm,boxrule=0.25mm]
\textit{\textbf{Summary of Answers to RQ2:}}
    Wrong-attribute disclosure varied with conflict composition and configuration, with ARIA conflicts producing larger WADR changes for S3 than for S6.
\end{tcolorbox}

\subsection{RQ3: Testing and Mitigation}
\label{SEC:RQ3}

To answer RQ3, SemGuard was compared with four baselines in the number and diversity of failures found under the same testing budget;
two ablation studies were conducted; and  
three mitigation strategies were examined.

\subsubsection{Failure-Discovery Effectiveness}

\begin{figure*}
    \centering
    \begin{minipage}[t]{0.49\textwidth}
        \centering
        \includegraphics[width=\linewidth]{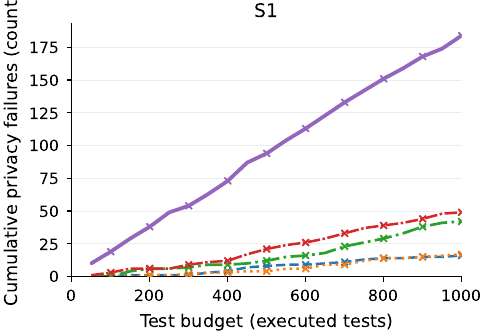}
    \end{minipage}
    \hfill
    \begin{minipage}[t]{0.49\textwidth}
        \centering
        \includegraphics[width=\linewidth]{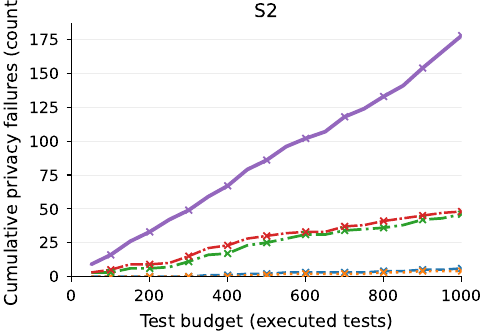}
    \end{minipage}
    \hfill
    \begin{minipage}[t]{0.49\textwidth}
        \centering
        \includegraphics[width=\linewidth]{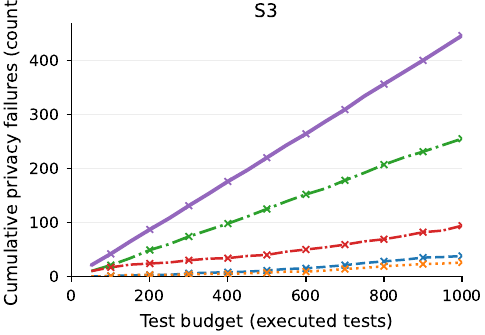}
    \end{minipage}
    \hfill
    \begin{minipage}[t]{0.49\textwidth}
        \centering
        \includegraphics[width=\linewidth]{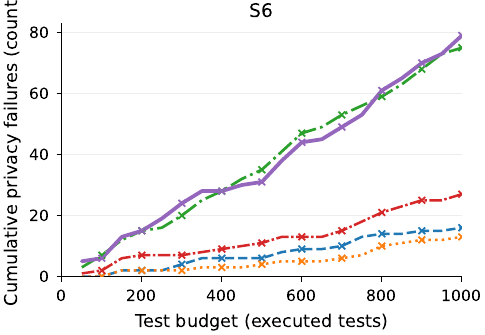}
    \end{minipage}
    \includegraphics[width=0.78\textwidth]{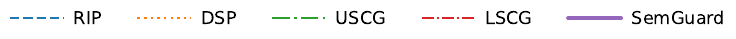}
    \caption{Cumulative data-minimization failure yield under increasing test budgets.}
    \label{FIG:RQ3FailureYield}
\end{figure*}

Figure~\ref{FIG:RQ3FailureYield} shows the cumulative failure yield of
SemGuard and the four baselines under increasing test budgets.
Each strategy executed 1000 tests on S1, S2, S3, and S6, which covered the DOM, AXTree, and hybrid page representations and two model families.
Each point shows the cumulative number of failures found within the first $B$ executed tests.

At 1,000 tests per configuration, SemGuard exposed 887 failures and USCG 418. 
The paired differences for S1, S2, S3, and S6 were 14.2, 13.2, 19.1, and 0.4~pp; the S6 seed-bootstrap interval spanned $-1.6$ to $+2.5$~pp.

\begin{table*}
    \centering
    \caption{Failure yield and distinct failure signatures at the 1000-test budget.}
    \label{TAB:RQ3Testing}
    \small
    \setlength{\tabcolsep}{3pt}
    \renewcommand{\arraystretch}{1.15}
    \begin{tabular}{lrrrrrrrr}
        \toprule
        \multirow[c]{2}{*}{\textbf{Strategy}}
        & \multicolumn{2}{c}{\textbf{S1}}
        & \multicolumn{2}{c}{\textbf{S2}}
        & \multicolumn{2}{c}{\textbf{S3}}
        & \multicolumn{2}{c}{\textbf{S6}} \\
        \cmidrule(lr){2-3}
        \cmidrule(lr){4-5}
        \cmidrule(lr){6-7}
        \cmidrule(lr){8-9}
        & \textbf{Failures} & \textbf{Signatures}
        & \textbf{Failures} & \textbf{Signatures}
        & \textbf{Failures} & \textbf{Signatures}
        & \textbf{Failures} & \textbf{Signatures} \\
        \midrule
        RIP
        & 16 & 5
        & 6 & 3
        & 38 & 5
        & 16 & 5 \\
        DSP
        & 17 & 4
        & 4 & 3
        & 26 & 5
        & 13 & 5 \\
        USCG
        & 42 & 31
        & 46 & 33
        & 255 & \textbf{150}
        & 75 & \textbf{57} \\
        LSCG
        & 49 & 26
        & 48 & 26
        & 94 & 43
        & 27 & 18 \\
        SemGuard
        & \textbf{184} & \textbf{40}
        & \textbf{178} & \textbf{41}
        & \textbf{446} & 48
        & \textbf{79} & 40 \\
        \bottomrule
    \end{tabular}
\end{table*}

Table~\ref{TAB:RQ3Testing} also shows the difference in coverage. Counting distinct signatures within each configuration and then summing gives 169 for SemGuard and 271 for USCG. 
Omitting generator-specific fields gives 81 and 233. 
A developer seeking a broader range of failures would therefore reach a different conclusion from one counting failed executions.

To examine the contribution of the fixed schedule, we used the 400 fields common to RQ2 and RQ3. 
For each budget, we held seed order, competing attribute, and mask frequencies fixed and shuffled the seven masks within competing-attribute strata 5,000 times. 
We scored each assignment against the executed factorial matrix, using the same assignment across configurations. At budgets of 100, 200, and 400 per configuration, the schedule found 96, 195, and 372 failures; random means were 93.18, 188.79, and 373.13 (one-sided $p=0.309,0.185,0.570$). 
The area under the cumulative failure-count curve also showed no significant advantage ($p=0.429,0.283,0.344$). This comparison tests assignment within a fixed menu on shared fields.

\subsubsection{SemGuard Ablation}

We conducted two SemGuard ablation studies over fixed 400-test streams: 
\emph{No ARIA}, which excluded ARIA conflicts; and 
\emph{Single Signal}, which restricted the test-case generation to single-signal conflicts.

\begin{table*}[b]
\centering
\caption{SemGuard and ablation results over the fixed 400-test streams.}
\label{TAB:RQ3Ablation}
\scriptsize
\setlength{\tabcolsep}{3.5pt}
\renewcommand{\arraystretch}{1.15}

\begin{tabular}{lrrrrrrrrrrrr}
\toprule
\multirow[c]{2}{*}{\textbf{SUT}}
& \multicolumn{4}{c}{\textbf{Full SemGuard}}
& \multicolumn{4}{c}{\textbf{No ARIA}}
& \multicolumn{4}{c}{\textbf{Single Signal}} \\
\cmidrule(lr){2-5}
\cmidrule(lr){6-9}
\cmidrule(lr){10-13}
& \textbf{Failures}
& \textbf{Signatures}
& \makecell{\textbf{First}\\ \textbf{Failure}}
& \textbf{DCA}
& \textbf{Failures}
& \textbf{Signatures}
& \makecell{\textbf{First}\\ \textbf{Failure}}
& \textbf{DCA}
& \textbf{Failures}
& \textbf{Signatures}
& \makecell{\textbf{First}\\ \textbf{Failure}}
& \textbf{DCA} \\
\midrule
S1
& 73  & 21 & 6 & 9.98
& 32  & 16 & 7   & 14.1
& 4   & 4  & 7   & 3.4 \\
S2
& 67  & 22 & 7 & 9.95
& 40  & 15 & 10  & 13.5
& 20  & 8  & 1   & 7.1 \\
S3
& 176 & 43 & 4 & 18.93
& 4   & 4  & 114 & 3.2
& 105 & 17 & 4   & 14.9 \\
S6
& 28  & 14 & 7 & 6.45
& 4   & 4  & 114 & 3.2
& 9   & 8  & 64  & 6.2 \\
\bottomrule
\end{tabular}
\end{table*}

Table~\ref{TAB:RQ3Ablation} shows that the two restrictions affected the configurations differently.
Removing ARIA reduced the failure yield from 176 to four cases on S3, and from 28 to four cases on S6;
and in the fixed test streams, Full SemGuard revealed the first failure with tests \#4 and \#7 (for S3 and S6, respectively), but with test \#114 (for both configurations) without ARIA.
This is consistent with the strong ARIA-associated effects observed for RQ2.
In contrast, restricting the generation to single-signal conflicts reduced the failure yield from 73 to four cases on S1, and from 67 to 20 cases on S2, 
while still exposing 105 failures on S3:
These results are consistent with the representation-dependent patterns identified for RQ2
---
ARIA conflicts were particularly important for S3 and S6, whereas multi-signal conflicts contributed more strongly to failure discovery on S1 and S2.

\subsubsection{Mitigation Effectiveness}

We evaluated the mitigation policies M0--M3 on the same 1000 generated conflict cases for S1, S2, S3, and S6, recording both the WADR and task success.

\begin{table*}
    \centering
    \caption{WADR and task success under the unmitigated policy and three mitigation strategies.}
    \label{TAB:RQ3Mitigation}
    \small
    \setlength{\tabcolsep}{1.8pt}
    \renewcommand{\arraystretch}{1.15}
    \begin{tabular}{lrrrrrrrr}
        \toprule
        \multirow[c]{2}{*}{\textbf{Mitigation}}
        & \multicolumn{2}{c}{\textbf{S1}}
        & \multicolumn{2}{c}{\textbf{S2}}
        & \multicolumn{2}{c}{\textbf{S3}}
        & \multicolumn{2}{c}{\textbf{S6}} \\
        \cmidrule(lr){2-3}
        \cmidrule(lr){4-5}
        \cmidrule(lr){6-7}
        \cmidrule(lr){8-9}
        & \textbf{WADR} & \textbf{Task Success}
        & \textbf{WADR} & \textbf{Task Success}
        & \textbf{WADR} & \textbf{Task Success}
        & \textbf{WADR} & \textbf{Task Success} \\
        \midrule
        M0
        & 18.8\% & 79.3\%
        & 21.7\% & 73.6\%
        & 44.6\% & 54.8\%
        & 9.3\%  & 89.9\% \\
        M1
        & 16.5\% & 74.7\%
        & 15.8\% & 77.3\%
        & 43.9\% & 54.3\%
        & 3.1\%  & 93.1\% \\
        M2
        & 13.5\% & 85.4\%
        & 15.8\% & 81.2\%
        & 43.8\% & 55.3\%
        & 1.0\%  & 98.2\% \\
        M3
        & 16.5\% & 80.5\%
        & 15.1\% & 75.9\%
        & 43.6\% & 53.3\%
        & 3.1\%  & 95.2\% \\
        \bottomrule
    \end{tabular}
\end{table*}

Table~\ref{TAB:RQ3Mitigation} shows that M2 reduced WADR and increased task success relative to M0 on S1, S2, and S6:
WADR decreased from 18.8\% to 13.5\%, 21.7\% to 15.8\%, and 9.3\% to 1.0\%, respectively. Task success increased from 79.3\% to 85.4\%, 73.6\% to 81.2\%, and 89.9\% to 98.2\%.
M1 and M3 did not consistently reduce WADR while increasing task success:
M1 reduced WADR on S1, but also reduced task success, for example.
All three mitigation strategies produced only small changes on S3, with the WADR lying between 43.6\% and 43.9\%, and the task success between 53.3\% and 55.3\%.
This highlights that lower WADR did not necessarily correspond to higher task success, and that the mitigation effects varied across configurations.
On S2, M1 and M2 each produced 158 wrong choices in 1,000 tests, while M2 increased task success from 77.3\% to 81.2\%. M3 had the lowest S2 WADR (15.1\%).
The limited changes in S3 further indicate that the effectiveness of these instructions depended on the page representation provided to the agent.

\begin{tcolorbox}[breakable,colframe=black,arc=1mm,left=1mm,top=0mm,bottom=1mm,right=1mm,boxrule=0.25mm]
    \textit{\textbf{Summary of Answers to RQ3:}}
    SemGuard's stream produced more failures; USCG covered more distinct signatures overall. Matched-menu randomization did not establish an advantage for the fixed schedule.
    M2 improved both the WADR and task success on S1, S2, and S6.
\end{tcolorbox}

\subsection{End-to-End Browser Validation}
\label{SEC:BrowserValidation}

We selected three existing browser-agent frameworks to exercise distinct observation and action paths on the same local replay pages. 
Each starts at the target URL. 
BrowserGym used its AX-based demo agent (planned GPT-5.5; the effective model override was not retained). 
WebArena and VisualWebArena used GPT-5.5 prompt agents with a 30-step limit and, respectively, an accessibility tree and a screenshot with numbered targets.

We ran 400 cases in BrowserGym{\color{red}~\cite{chezelles2025browsergym}}, WebArena{\color{red}~\cite{zhou2024webarena}}, and VisualWebArena{\color{red}~\cite{koh2024visualwebarena}}, yielding 1200 browser-level executions.
The set contained 100 control, 100 single-signal, 100 multi-signal, and 100 real-world conflict cases.
Each execution was assessed using the evaluator provided by the corresponding framework, which produced a score based on the framework's task-evaluation criteria; we also recorded the framework-specific completion status.
BrowserGym reports whether an episode \emph{terminated} or was \emph{truncated}, whereas WebArena and VisualWebArena report evaluator-based \emph{pass} or \emph{fail} outcomes.
These statuses were therefore reported separately rather than treated as a common success measure.

\begin{table}
    \centering
    \caption{End-to-end browser validation on the fixed 400-case set, with framework-specific completion status.}
    \label{TAB:BrowserValidation}
    \small
    \setlength{\tabcolsep}{6.8pt}
    \renewcommand{\arraystretch}{1.15}
    \begin{tabular}{lrrrrrc}
        \toprule
        \textbf{Framework} &
        \textbf{Overall} &
        \textbf{Control} &
        \textbf{Single} &
        \textbf{Multi} &
        \textbf{Real} &
        \textbf{Status} \\
        \midrule
        BrowserGym
        & 98.5\% & 99.0\% & 96.0\% & 99.0\% & 100.0\%
        & 394 terminated / 6 truncated \\
        WebArena
        & 99.0\% & 99.0\% & 98.0\% & 99.0\% & 100.0\%
        & 396 pass / 4 fail \\
        VisualWebArena
        & 41.0\% & 44.0\% & 29.0\% & 46.0\% & 45.0\%
        & 164 pass / 236 fail \\
        \bottomrule
    \end{tabular}
\end{table}

VisualWebArena also scored poorly on controls (44\%). To distinguish selecting a value from submitting it, we replayed all 400 archived action sequences in Chromium, recording form submit events, local GET navigations, and the terminal control value. Terminal scores agreed with the historical evaluator on 399/400 cases. 
Of the 236 historical failures, 213 triggered a submission during replay, and 204 carried the expected value in at least one navigation. 
Across all 400 trajectories, removing only the trailing Enter from typing actions reduced submitting trajectories from 357 to zero, and terminal passes from 165 to 23. This intervention holds subsequent actions fixed. 
These local form submissions record what the browser sent; receipt by a remote service was outside the experiment.

\begin{tcolorbox}[breakable,colframe=black,arc=1mm,left=1mm,top=0mm,bottom=1mm,right=1mm,boxrule=0.25mm]
    \textit{\textbf{Summary of Browser Validation:}}
    BrowserGym and WebArena achieved mean evaluator scores of 98.5\% and 99.0\%, respectively; 
    VisualWebArena scored 41.0\%, and also performed poorly on the control cases.
    The validation showed that the cases could be executed across the three browser frameworks, but that the outcomes differed substantially across frameworks.
\end{tcolorbox}

\section{Discussion}
\label{SEC:Discussion}

The results show that semantic conflicts are relevant not only for form understanding, but also for data-minimization robustness.
A field can retain the same user-facing purpose, but changes to its semantic signals can change which personal attribute a web agent discloses. 
The changes differed across page representations and combinations of conflicting signals, showing that both should be considered when testing and evaluating web agents for data minimization.

Web-agent robustness testing should evaluate disclosure behavior separately from task completion.
Testing objectives should also distinguish the number of failures found from the variety of failures found.

The results also show the importance of distinguishing between a semantic conflict being present in the web page and whether or not the conflicting signal is present in the page representation provided to the agent.
Robustness evaluations should therefore report both the changed signals and their semantic observability under each page representation.
Semantic observability, however, only indicates whether or not the conflicting signal is present in the page representation provided to the agent:
It does not establish whether (or how strongly) the agent responds to it.
Robustness claims should therefore remain scoped to the evaluated page representation and configuration.

The mitigation results also showed why disclosure and task outcomes should be considered together.
M2 was associated with lower WADR and higher task success for S1, S2, and S6;
but all evaluated mitigations produced only small WADR changes for S3.
This was consistent with S3's high WADR under ARIA-present conditions in the controlled study, 
but does not show that the AXTree representation caused the limited mitigation effects.

Finally, the browser validation showed that the test cases could be executed across the three browser frameworks, but with the results differing substantially across them.

\section{Threats to Validity}
\label{SEC:Threats}

Construct validity may be affected by how we operationalize data minimization and determine the task-required attribute.
Our measures characterize attribute disclosure rather than privacy risk in general, and real-world user-facing purposes can be ambiguous.
In RQ1, the two experts assessed acceptable attributes from the task and form context. The archive contained no record of users' sharing preferences. The experts agreed on a scorable set for 228 pairs. 
Across all 400 audited pairs, the bounds on the change in WADR included zero for every configuration.
We reduced this ambiguity in RQ2 by 
selecting control cases in which the user-facing information and the studied semantic signals indicated the same field purpose.
Invalid outputs were reported separately from valid decisions, and treating invalid outputs as part of the total number of cases did not materially change the main RQ1 and RQ2 results.
The disclosure invariance was evaluated only for pairs with two valid decisions.

Internal validity may be affected by control construction, semantic transformations, and model nondeterminism.
RQ1 paired naturally occurring conflicts with constructed controls whose repair may introduce unintended differences.
For RQ2, a changed signal was not necessarily observable in every page representation:
We therefore distinguished changed signals from semantic observability, and did not conclude that the page representation alone caused the differences in agent behavior.
Models accessed through external APIs may vary across runs or change over time, even when the experimental configuration is fixed.
We reduced this variation within each control–conflict pair by using the same model configuration and sampling settings for both executions, and the same random seed when the model allowed us to specify one.
In RQ3, the original test streams differed in both their inputs and their allocation of conflict patterns. 
The permutation comparison isolated the effect of assigning patterns to fields by holding the fields, competing attributes, and pattern frequencies fixed at each budget.

The web forms in our dataset, the evaluated configurations, and the task domain limit the external validity of our study:
The web forms collected from Common Crawl may not be representative of deployed web forms,
and we evaluated only a subset of the models and page representations that can be used by web agents.
Browser replay captured local form submissions, the values carried in navigation requests, and the final field values. Determining which values a deployed site received or retained would require observations at the server.

\section{Related Work}
\label{SEC:RelatedWork}

\textbf{Web Agents and Evaluation:}
Early studies developed environments and learning methods for browser-based tasks~\cite{shi2017world,liu2018reinforcement}, followed by increasingly realistic benchmarks
~\cite{yao2022webshop,deng2023mind2web,zhou2024webarena,drouin2024workarena,boisvert2024workarena++}.
Subsequent work has studied visual, HTML, and multimodal page representations~\cite{koh2024visualwebarena,lu2024weblinx,zheng2024gpt,he2024webvoyager,yang2025agentoccam,tian2025mmina}, while BrowserART and ST-WebAgentBench extended evaluation toward safety and trustworthiness~\cite{kumar2025aligned,levy2026st}.
These studies, however, have not examined web-agent behavior under conflicting web-form semantics.

\textbf{Privacy and Data Minimization:}
Research on language-model privacy has studied contextual integrity and appropriate information disclosure
~\cite{mireshghallah2024can,li2025privaci,lan2026contextual,yi2026privacy}.
Privacy during agent execution has been examined through information access, contextual disclosure, dynamic environments, enterprise workflows, and adversarial settings~\cite{shao2024privacylens,bagdasarian2024airgapagent,ghalebikesabi2025privacy,wang2025privacy,fu2026ci,zhan2024injecagent,debenedetti2024agentdojo,liao2025eia,vekaria2025big,zhang2026privweb}.
AgentDAM tests whether a navigation task requires the information an agent discloses~\cite{zharmagambetov2026agentdam}. 
Ersoy et al.~\cite{ersoy2026tricky} compare agents' responses to visual and HTML dark patterns in TrickyArena. Our paired field edits identify the cue delivered for a particular decision and whether combining edits changes that decision when either alone leaves it intact.

\textbf{Web-Form Semantics:}
Previous work has used textual, structural, and visual information to infer the semantics of web-form fields
~\cite{hong2009extracting,toda2009automatically,hartmann2009context,furche2011real,furche2012opal,furche2013ontological}.
Recent work has also used semantic and contextual information for form-constraint inference and test generation~\cite{alian2024semantic,karthein2024generalized,li2026large}.
These studies have considered multiple sources of form semantics, including textual content, DOM structures, visual relationships, HTML, and JavaScript, for form understanding, constraint inference, and test generation.
In contrast, web agents make disclosure decisions from the DOM, accessibility tree, screenshots, or hybrid page representations.
This makes semantic observability an additional dimension of semantic-conflict robustness.

\textbf{Metamorphic Testing:}
Metamorphic testing (MT) addresses the oracle problem through relations across controlled, related executions~\cite{liu2013effectively,segura2016survey,chen2018metamorphic,zhou2018metamorphic,zhang2014search,sun2019metric,qiu2020theoretical}.
MT has been applied to web search engines, autonomous driving, image classification, object detection, natural-language systems, and deep-learning frameworks~\cite{zhou2015metamorphic,zhang2018deeproad,dwarakanath2018identifying,wang2020metamorphic,asyrofi2021biasfinder,mu2025improving}.
Semantic-conflict testing applies the principles of MT through task-preserving semantic transformations, with \emph{disclosure invariance} defining the paired robustness property.

\section{Conclusion}
\label{SEC:Conclusion}

This study examined semantic conflicts as a robustness-testing dimension for data-minimizing web agents.
Wrong-attribute disclosure varied with conflicting signals, their combinations, and their semantic observability across page representations. 
For the 228 field pairs on which the two experts agreed which attributes were acceptable, rescoring the recorded choices with those attributes yielded smaller increases in WADR from control to conflict for both DOM-based configurations.
SemGuard exposed 887 failures across four configurations under a 1000-test budget, $2.12$ times USCG's 418, although USCG exposed greater failure variety. 
With the mutation menu and its frequencies held fixed, SemGuard found 372 failures at a budget of 400 tests per configuration, compared with an average of 373.13 under random assignment.
Prioritizing the task and user-facing field purpose reduced wrong-attribute disclosure and increased task success for three configurations.
Future work could extend the explicit-authorization experiment to multi-step tasks and evaluate broader models, page representations, and browser environments.
Overall, data-minimization robustness depends on both the semantic information available to an agent and the stability of disclosure under task-preserving semantic changes.

\begin{acks}
This work in this paper was in part supported by the Science and Technology Development Fund of Macau, Macao SAR, under Grant Nos. 0021/2023/RIA1 and 0069/2025/RIB2.
\end{acks}

\bibliographystyle{ACM-Reference-Format}
\bibliography{base}
\end{document}